\documentclass[12pt]{article}

\usepackage[margin=1in]{geometry}
\usepackage{amsmath,amssymb,amsthm}
\usepackage{setspace}
\usepackage{booktabs}
\usepackage{graphicx}
\usepackage[hidelinks]{hyperref}
\usepackage[natbibapa]{apacite}

\allowdisplaybreaks
\newtheorem{proposition}{Proposition}
\newtheorem{corollary}{Corollary}
\newtheorem{assumption}{Assumption}
\theoremstyle{remark}
\newtheorem{remark}{Remark}

\newcommand{\bank}{\mathcal{I}}
\newcommand{\Foc}{\mathcal{F}}
\newcommand{\Nf}{\mathcal{B}}
\newcommand{\Adm}{\mathcal{A}}
\newcommand{\obs}{\mathrm{obs}}
\newcommand{\dd}{\,\mathrm{d}}
\newcommand{\R}{\mathbb{R}}

\title{Ability Posteriors as Priors: An Exact Factorization for Item-Subset Inference in Adaptive Tests}
\author{Paul A. Jewsbury\\ Duolingo}
\date{November 19, 2026}

\begin{document}

\maketitle

\begin{abstract}
\noindent
Computerized adaptive tests drawn from large item banks, such as the Duolingo English Test, produce large, sparse response data. Under adaptive administration, the missing responses are ignorable for analyses that model each examinee's complete observed response vector, but not for analyses of item subsets extracted from it. Full-vector modeling can be computationally prohibitive when interest centers on a small \emph{focal} subset of items, as in new-item calibration, comparison of item variants, or audits of differential item functioning. We analyze a two-stage approach: each examinee's ability posterior is first computed from their nonfocal responses, with the nonfocal item parameters fixed at their operational values. Any model for the focal responses is then fit with these posteriors as person-specific ability priors and no population ability model. We prove that the result is exactly the inference from the full observed-vector model with nonfocal parameters fixed: the adaptive design remains ignorable, focal parameters are identified on the operational metric without linking, examinees who saw no focal items can be dropped without loss, and computation scales with the focal data alone. We state the conditions under which the equivalence holds, compare ways of representing the first-stage posteriors, and verify the equivalence in a simulation.

\end{abstract}

\section{Introduction}\label{sec:intro}

Large-scale digital assessments increasingly administer computerized adaptive tests (CATs) from very large item banks. The Duolingo English Test (DET), the motivating application for this paper, selects items adaptively during the session and maintains a bank of tens of thousands of items, so that any given item is seen by only a small fraction of examinees, limiting item exposure and the associated security risks \citep{settles2020,naismith2026,belzak2026}. The resulting person-by-item response matrix is sparse by design, and each examinee's administered set is determined in real time from their own responses.

Testing programs routinely need inferences about a focal subset of this bank: calibrating new items, comparing paired item variants that differ in some modification such as regional spelling or the accent of an audio stimulus, auditing items for measurement non-invariance or differential item functioning (DIF), and monitoring parameter drift. In each case, the analyst typically wants to fit a purpose-built item response theory (IRT) model to the focal responses alone, often with explanatory structure, random item effects, or DIF parameters.

Adaptive designs complicate the analysis of focal items apart from nonfocal ones. Which items an examinee sees depends on their earlier responses, so whether a focal response is missing depends on the nonfocal responses. If the focal responses are extracted and analyzed on their own with standard methods, the missingness is not ignorable and the item parameter estimates are biased \citep{mislevywu1996,glas2000,eggenverhelst2011,jewsburyluvanrijn2024}.

The standard remedy is to model each examinee's complete observed response vector. Because adaptive selection depends only on responses already observed, the unadministered responses are missing at random (MAR) in the sense of \citet{rubin1976}, and direct-likelihood or Bayesian inference that conditions on all observed responses can ignore the selection mechanism \citep{mislevywu1996,mislevychang2000,eggenverhelst2011,jewsburyluvanrijn2024,jewsburyvanrijn2020,jewsburyvanrijn2025}. The cost is scale. A complete-vector model must include every item that any examinee in the analysis saw, and each of those items needs enough responses to be estimated, so the model can reach thousands of items and millions of sessions. Models of that size are fit with specialized software; the DET bank, for example, is calibrated by a custom Markov chain Monte Carlo (MCMC) engine built for large sparse response data \citep{nydickliaolockwood2026}. Such engines scale because they are specialized, whereas the focal models of interest need the flexibility of general-purpose software, which cannot handle a problem of this size.

This paper analyzes a factorization that makes analysis of item subsets practical while preserving ignorability exactly. The approach has two stages:
\begin{enumerate}
  \item \textbf{Stage 1 (nonfocal posterior).} For each examinee, compute the posterior distribution of ability given only that examinee's \emph{nonfocal} responses, with the nonfocal item parameters fixed at their previously calibrated operational values. This computation is a byproduct of, or a minor variation on, operational scoring.
  \item \textbf{Stage 2 (focal analysis).} Fit the focal-item model to the focal responses only, giving each examinee's ability an informative, person-specific prior equal to their Stage-1 posterior. No population ability distribution appears in Stage 2.
\end{enumerate}
Our main result (Proposition~\ref{prop:equiv}) is that the Stage-2 likelihood for the focal item parameters equals, up to a multiplicative constant, the likelihood of the joint model for the full observed response vector with the nonfocal parameters fixed, so the two analyses yield identical inferences. Three consequences follow. First, because the Stage-2 priors already condition on the nonfocal responses, the two-stage analysis is a valid direct-likelihood or Bayesian analysis despite the adaptive design. Second, the focal parameters are identified on the operational ability metric, with no linking step and no arbitrary identification constraints. Third, examinees who answered no focal item contribute only a constant to the likelihood and can be dropped, so computation scales with the focal data alone.

The construction is related to, but distinct from, methods for the online calibration of pretest items in CATs. Stocking's (\citeyear{stocking1988}) Method~A fixes each examinee's ability at a point estimate from the operational items and calibrates the pretest items conditionally on it. The one-EM-cycle (OEM) method \citep{wainermislevy2000} computes each examinee's ability posterior from their operational responses, with operational item parameters fixed, and performs a single M-step for the pretest parameters; the multiple-EM-cycle (MEM) method \citep{ban2001} continues to iterate, recomputing each posterior at every cycle from the operational and pretest responses jointly. Run to convergence, MEM is an instance of fixed item parameter calibration \citep{kim2006} and maximizes the same full observed-vector likelihood that Stage~2 reproduces. The methods differ only in how the computation is organized. Fixed-parameter calibration and MEM carry every examinee's complete response vector, together with the operational item parameters, into the estimation software and re-evaluate the operational responses' contribution at every iteration. The two-stage construction evaluates that contribution once, outside the focal analysis, and passes it forward as a person-specific prior, so that the focal analysis requires neither the nonfocal responses nor the nonfocal item parameters.

Our contributions are (a) the two-stage organization, in which nonfocal information enters the focal analysis only through precomputed person-specific priors, so that the focal analysis can be run in general-purpose software on the focal data alone; (b) a missing-data formulation and a proof that this organization is exact, reproducing the full-vector likelihood with nonfocal parameters fixed; (c) the conditions under which exactness holds; and (d) a comparison of ways to represent and propagate the first-stage posteriors. Section~\ref{sec:setting} states the setting and the ignorability argument, Section~\ref{sec:twostage} the construction, its exactness, caveats, and implementation, Section~\ref{sec:simulation} a simulation, and Section~\ref{sec:discussion} relates the construction to existing calibration methods, addresses uncertainty in the operational parameters, and discusses its limitations.

\section{Adaptive Administration and Ignorability}\label{sec:setting}

\subsection{Notation and assumptions}

Examinees are indexed by $j = 1, \dots, N$ and items by $i$ in the bank $\bank$. The bank is partitioned into a focal set $\Foc$, whose parameters are the target of inference, and a nonfocal set $\Nf = \bank \setminus \Foc$, whose parameters were calibrated previously on operational data.

Examinee $j$ has a latent ability $\theta_j \in \R^K$, drawn from a population distribution with density $f(\theta; \lambda)$, which was multivariate normal in the motivating application. Item $i$ has parameters $\xi_i$ and a response model $P_i(y \mid \theta; \xi_i)$, a density with respect to a suitable dominating measure, so that dichotomous, polytomous, and continuous scored responses are all covered. Each examinee has a complete response vector $(y_{ij})_{i \in \bank}$, regarded as latent, whose components are conditionally independent given $\theta_j$ (local independence). Write $\xi_\Foc = (\xi_i)_{i \in \Foc}$, $\xi_\Nf = (\xi_i)_{i \in \Nf}$, and $\xi = (\xi_\Foc, \xi_\Nf)$.

\begin{assumption}[Known nonfocal structure]\label{ass:known}
The nonfocal item parameters and the population parameters are fixed at known values $\xi_\Nf^\ast$ and $\lambda^\ast$, obtained from prior operational calibration and treated as constants throughout.
\end{assumption}

Assumption~\ref{ass:known} mirrors operational practice: the parameters that score and route the test are, at analysis time, known quantities, typically estimated from samples orders of magnitude larger than any focal analysis. This assumption can be relaxed (see Section~\ref{sec:calunc}). The focal parameters $\xi_\Foc$ are unknown and may carry hierarchical structure---random item effects, DIF contrasts, covariate regressions with hyperparameters $\eta$---in which case ``inference about $\xi_\Foc$'' should be read as inference about all focal-side unknowns $(\xi_\Foc, \eta)$.

The test is administered sequentially. At step $t$, an action $v_{jt} \in \bank \cup \{\mathsf{stop}\}$ is taken; if $v_{jt} = i \in \bank$, item $i$ is administered, meaning that $y_{ij}$ is observed. Let $T_j$ denote the (possibly data-dependent) number of items administered, so that $v_{jt} \in \bank$ for $t \leq T_j$ and administration ends with the terminal action $v_{j,T_j+1} = \mathsf{stop}$. The test length may be fixed in advance or determined adaptively; a fixed length is the special case of a deterministic stopping rule. For $t \leq T_j$, let $h_{jt} = (v_{j1}, y_{v_{j1} j}, \dots, v_{jt}, y_{v_{jt} j})$ denote the interaction history through step $t$, with $h_{j0}$ empty. Let $d_j = (v_{j1}, \dots, v_{jT_j})$ be the realized design, $\Adm_j \subseteq \bank$ the administered set, and $y_j^{\obs} = (y_{ij})_{i \in \Adm_j}$ the observed responses. No item is administered more than once, so the entries of $d_j$ are distinct and $\Adm_j$ has $T_j$ elements. Write $\Adm_j^{\Foc} = \Adm_j \cap \Foc$ and $\Adm_j^{\Nf} = \Adm_j \cap \Nf$, with response subvectors $y_j^{\Foc}$ and $y_j^{\Nf}$.

\begin{assumption}[Selection through observed responses]\label{ass:selection}
Each action is chosen by a possibly randomized policy that depends only on the interaction history and on exogenous inputs:
\begin{equation}\label{eq:policy}
\Pr\bigl(v_{jt} = v \mid h_{j,t-1},\, \theta_j,\, (y_{ij})_{i \in \bank}\bigr) \;=\; q_t\bigl(v \mid h_{j,t-1};\, \phi\bigr),
\end{equation}
for all $v \in \bank \cup \{\mathsf{stop}\}$ and every step $t$ at which an action is taken, where $\phi$ collects the (possibly unknown) parameters of the selection algorithm, including exposure-control randomization, and $q_t$ is a conditional distribution.
\end{assumption}

\begin{assumption}[Distinctness]\label{ass:distinct}
The selection parameters $\phi$ are distinct from $(\xi_\Foc, \eta)$: the parameter space is a product space and, in Bayesian analyses, the priors are independent.
\end{assumption}

Assumption~\ref{ass:selection} is the defining property of adaptive administration: interim ability estimates, information-based selection, content balancing, randomesque exposure control, and fixed or adaptive stopping rules are all functions of the history and exogenous randomness. It excludes selection that depends on ability through channels other than the modeled responses, such as routing on response times or on performance in unmodeled task types.

\subsection{Ignorability}\label{sec:ignorability}

Under Assumption~\ref{ass:selection}, the design factors out of the observed-data likelihood. Define
\begin{equation}\label{eq:g}
g\bigl(d_j, y_j^{\obs}; \phi\bigr) \;=\; \Biggl[\prod_{t=1}^{T_j} q_t\bigl(v_{jt} \mid h_{j,t-1}; \phi\bigr)\Biggr]\, q_{T_j+1}\bigl(\mathsf{stop} \mid h_{j,T_j}; \phi\bigr),
\end{equation}
a function of the realized design and the observed responses only. Then, as shown in Appendix~\ref{app:derivation}, the joint density of the design and the observed responses is
\begin{equation}\label{eq:obslik}
p\bigl(d_j, y_j^{\obs} \mid \xi, \lambda, \phi\bigr)
\;=\;
g\bigl(d_j, y_j^{\obs}; \phi\bigr)
\int \prod_{i \in \Adm_j} P_i\bigl(y_{ij} \mid \theta; \xi_i\bigr)\, f(\theta; \lambda) \dd\theta .
\end{equation}
The first factor involves only $\phi$. The second is the ordinary IRT likelihood of the complete observed response vector, as if the administered set had been fixed in advance. In the terminology of \citet{rubin1976} and \citet{littlerubin2019}, the missingness of the unadministered items is MAR. Because Assumption~\ref{ass:known} leaves the focal-side unknowns $(\xi_\Foc, \eta)$ as the only free model parameters and Assumption~\ref{ass:distinct} makes $\phi$ distinct from them, the mechanism is ignorable for direct-likelihood and Bayesian inference.\footnote{Because the mechanism is defined generatively and sequentially, the derivation in Appendix~\ref{app:derivation} never invokes hypothetical values of unadministered items; the factorization holds at the realized data, the ``realized'' reading of MAR that suffices for direct-likelihood inference \citep{seaman2013}.} Equation~\eqref{eq:obslik} formalizes the principle that adaptive-test data must be analyzed with the full response pattern \citep{mislevywu1996,eggenverhelst2011,jewsburyluvanrijn2024}.

A likelihood built from the focal responses alone, by contrast, is not in general proportional to a valid likelihood. The probability that item $i$ is administered depends on $\theta$ through the routing,
\begin{equation}\label{eq:exposure}
p\bigl(\theta \mid i \in \Adm_j\bigr) \;\propto\; f(\theta;\lambda)\, \Pr\bigl(i \in \Adm_j \mid \theta\bigr) \;\neq\; f(\theta;\lambda) \quad \text{in general},
\end{equation}
so the examinees who answered a given focal item are a selected subpopulation, and integrating their abilities against $f$ misstates the likelihood. Finally, because the integrand in \eqref{eq:obslik} is a product over items, its factors can be grouped in any convenient way. Section~\ref{sec:twostage} groups the nonfocal factors with the population density.

\section{Two-Stage Inference with Nonfocal Posterior Priors}\label{sec:twostage}

\subsection{The construction}

\textbf{Stage 1.} For each examinee $j$, compute the posterior density of ability given the nonfocal responses only, under the operational parameters:
\begin{equation}\label{eq:stage1}
\pi_j(\theta) \;=\; \frac{1}{c_j}\, f(\theta; \lambda^\ast) \prod_{i \in \Adm_j^{\Nf}} P_i\bigl(y_{ij} \mid \theta; \xi_i^\ast\bigr),
\qquad
c_j \;=\; \int f(\theta; \lambda^\ast) \prod_{i \in \Adm_j^{\Nf}} P_i\bigl(y_{ij} \mid \theta; \xi_i^\ast\bigr) \dd\theta .
\end{equation}
The normalizer $c_j$ is the marginal likelihood of the nonfocal responses and never needs to be computed. When $\Adm_j^{\Nf} = \varnothing$, $\pi_j$ reduces to the population prior $f(\cdot; \lambda^\ast)$.

\textbf{Stage 2.} Fit the focal model to the focal responses only, treating the $\pi_j$ as fixed, person-specific priors:
\begin{equation}\label{eq:stage2}
\theta_j \sim \pi_j \ \text{independently across } j, \qquad
y_j^{\Foc} \mid \theta_j \sim \prod_{i \in \Adm_j^{\Foc}} P_i\bigl(\cdot \mid \theta_j; \xi_i\bigr),
\end{equation}
with whatever prior or hierarchical structure on $(\xi_\Foc, \eta)$ the analysis requires, and with no population distribution for $\theta$.

\subsection{Exactness}

\begin{proposition}[Exact factorization]\label{prop:equiv}
Under local independence and Assumption~\ref{ass:known}, the observed-response likelihood contribution of examinee $j$,
\[
\ell_j(\xi_\Foc) \;=\; \int \prod_{i \in \Adm_j} P_i\bigl(y_{ij} \mid \theta; \xi_i\bigr)\, f(\theta; \lambda^\ast) \dd\theta ,
\qquad \text{with } \xi_i = \xi_i^\ast \text{ for } i \in \Adm_j^{\Nf},
\]
satisfies, for every value of $\xi_\Foc$,
\begin{equation}\label{eq:factor}
\ell_j(\xi_\Foc) \;=\; c_j \int \prod_{i \in \Adm_j^{\Foc}} P_i\bigl(y_{ij} \mid \theta; \xi_i\bigr)\, \pi_j(\theta) \dd\theta ,
\end{equation}
with $c_j$ as in \eqref{eq:stage1} free of $\xi_\Foc$. Consequently, under Assumptions~\ref{ass:selection} and~\ref{ass:distinct}, the two-stage log-likelihood $\sum_j \log \int \prod_{i \in \Adm_j^{\Foc}} P_i(y_{ij} \mid \theta; \xi_i)\, \pi_j(\theta) \dd\theta$ differs from the full observed-data log-likelihood $\sum_j \log p(d_j, y_j^{\obs} \mid \xi_\Foc, \xi_\Nf^\ast, \lambda^\ast, \phi)$ built from \eqref{eq:obslik} by the additive constant $\sum_j \log c_j + \sum_j \log g(d_j, y_j^{\obs}; \phi)$, which involves neither $\xi_\Foc$ nor $\eta$. Maximum likelihood estimates, observed-information standard errors, profile likelihoods, and likelihood-ratio statistics for $(\xi_\Foc, \eta)$ coincide between the two formulations, and for any prior $p(\xi_\Foc, \eta)$ the Bayesian posteriors coincide exactly. Each examinee's Stage-2 posterior for $\theta_j$ likewise coincides with the posterior of $\theta_j$ given the complete observed vector: the two unnormalized densities differ only by the constant $c_j$.
\end{proposition}

\begin{proof}
By local independence, split the product over $\Adm_j$ into its focal and nonfocal parts and group the nonfocal factors with the population density:
\begin{align*}
\ell_j(\xi_\Foc)
&= \int \Biggl[\prod_{i \in \Adm_j^{\Foc}} P_i\bigl(y_{ij} \mid \theta; \xi_i\bigr)\Biggr]
\Biggl[\prod_{i \in \Adm_j^{\Nf}} P_i\bigl(y_{ij} \mid \theta; \xi_i^\ast\bigr)\, f(\theta; \lambda^\ast)\Biggr] \dd\theta \\
&= c_j \int \prod_{i \in \Adm_j^{\Foc}} P_i\bigl(y_{ij} \mid \theta; \xi_i\bigr)\, \pi_j(\theta) \dd\theta,
\end{align*}
using \eqref{eq:stage1}. Under Assumption~\ref{ass:known}, $c_j$ depends only on data and known constants. The remaining claims follow because additive constants in the log-likelihood do not affect derivatives in $(\xi_\Foc, \eta)$ or posterior densities \citep{rubin1976}.
\end{proof}

\begin{corollary}[Ignorability inherited]\label{cor:ignorable}
Under Assumptions~\ref{ass:selection} and~\ref{ass:distinct}, the two-stage analysis is a valid direct-likelihood or Bayesian analysis in the presence of adaptive item selection: it reproduces, up to a constant, the observed-data likelihood \eqref{eq:obslik}, for which the design is ignorable.
\end{corollary}

\begin{corollary}[Identification on the operational metric]\label{cor:metric}
Because the Stage-2 priors $\pi_j$ are fixed distributions on the operational metric, $\xi_\Foc$ is identified on that metric. No linking, anchoring constraint, or post hoc rescaling is required.
\end{corollary}

\begin{corollary}[Exact subsampling]\label{cor:subsample}
Under Assumptions~\ref{ass:selection} and~\ref{ass:distinct}, an examinee with $\Adm_j^{\Foc} = \varnothing$ contributes the factor $g(d_j, y_j^{\obs};\phi)\, c_j$, which is free of $(\xi_\Foc, \eta)$. Such examinees can be dropped without changing inference about $(\xi_\Foc, \eta)$, even when focal exposure depends strongly on ability or on administration date.
\end{corollary}

\subsection{Scope and caveats}\label{sec:caveats}

\begin{remark}[The Stage-1 conditioning set]\label{rem:allnonfocal}
The exactness of Proposition~\ref{prop:equiv} requires Stage 1 to condition on the complete nonfocal observed vector, including responses collected after the focal items, and on nothing else. Conditioning on the focal responses lets the focal data enter twice, biasing the estimates and overstating precision. Dropping a nonfocal response while retaining any later observation is also not valid in general: whenever any retained later selection depends on the omitted response, as it typically does under adaptive selection, the design is non-ignorable. However, truncating at a stopping time and discarding everything beyond it is valid, though it discards information (Appendix~\ref{app:derivation}).
\end{remark}

\begin{remark}[Posteriors, not point estimates]\label{rem:posterior}
The object carried forward must be the posterior distribution. Fixing $\theta_j$ at an estimate $\hat\theta_j$ (e.g., Method A; \citealp{stocking1988}) discards its measurement error and biases the item parameter estimates \citep{ban2001,jewsburynydick2026}.
\end{remark}

\begin{remark}[No population model in Stage 2]\label{rem:nopop}
The priors $\pi_j$ already contain $f(\cdot; \lambda^\ast)$; reintroducing a population distribution or latent regression in Stage 2 would count that information twice, so the construction targets item-side estimands.
\end{remark}

\subsection{Implementation and computation}\label{sec:propagation}

Equation~\eqref{eq:stage1} rarely has closed form, so Stage 2 needs a numerical representation of each $\pi_j$. We consider three. A \emph{quadrature grid} stores $\log \pi_j$ on a fixed grid, making Stage-2 integrals exact up to grid error regardless of the shape of $\pi_j$. A \emph{normal summary} approximates $\pi_j$ by its mean and covariance \citep[cf.][]{owen1975}, justified by the asymptotic posterior normality of the latent trait \citep{changstout1993}. With dozens of scored nonfocal responses per dimension, as in the DET, the approximation is typically accurate, and it is the representation most convenient for general-purpose MCMC software. A third option uses draws $\theta_j^{(1)}, \dots, \theta_j^{(M)} \sim \pi_j$ in the Monte Carlo mixture
\begin{equation}\label{eq:mixture}
\hat\ell_j(\xi_\Foc) \;=\; \frac{1}{M} \sum_{m=1}^{M} \prod_{i \in \Adm_j^{\Foc}} P_i\bigl(y_{ij} \mid \theta_j^{(m)}; \xi_i\bigr),
\end{equation}
a simulated likelihood whose error vanishes as $M \to \infty$; the choice of $M$ parallels the choice of the number of imputations in plausible-value analysis \citep{jewsburymccaffrey2025}.

\section{Simulation Illustration}\label{sec:simulation}

We illustrate the construction in a simulation of an item-level CAT. The generating model is a unidimensional two-parameter logistic (2PL) model, $P_i(1 \mid \theta; a_i, b_i) = \{1 + \exp(-a_i(\theta - b_i))\}^{-1}$, with $\theta_j \sim \mathcal{N}(0,1)$. The nonfocal bank contains 400 items with $a_i$ uniform on $(0.7, 1.7)$ and $b_i$ uniform on $(-3, 3)$, generated once, fixed across replications, and treated as known (Assumption~\ref{ass:known}). Each of $N = 2{,}000$ examinees per replication answers 30 nonfocal items, selected by maximum Fisher information at the interim expected a posteriori (EAP) estimate with randomesque exposure control, a uniform draw among the five most informative available items \citep{kingsburyzara1989}. The focal pool contains twelve items, crossing $a \in \{0.8, 1.1, 1.4\}$ with $b \in \{-1.5, -0.5, 0.5, 1.5\}$. Each examinee answers three of them, unscored, one after each of nonfocal positions 10, 20, and 30. At each of these slots, one focal item not yet administered to that examinee is drawn with probability proportional to $\exp\{-(b_i - \hat\theta_j)^2 / (2 \times 0.75^2)\}$, where $\hat\theta_j$ is the current interim EAP, so that focal exposure is strongly but not deterministically matched to ability: the correlation between examinees' abilities and the difficulties of the focal items they received averaged 0.68. We ran 500 replications.

Four estimators of the focal $(a_i, b_i)$ were compared: (i) \emph{full-data MML}, marginal maximum likelihood \citep{bockaitkin1981} for each examinee's complete observed vector with the nonfocal parameters fixed; (ii) the \emph{two-stage} analysis with Stage-1 posteriors calculated using numerical quadrature; (iii) the two-stage analysis with each $\pi_j$ replaced by a normal density with matching mean and standard deviation; and (iv) \emph{naive MML}, fitting the focal responses alone under a $\mathcal{N}(0,1)$ population model. All marginal likelihoods were computed on a common 101-point grid on $[-5, 5]$ and maximized with analytic gradients under wide box constraints ($a \in [0.02, 20]$, $|b| \leq 8$). The reported 95\% intervals are Wald intervals from the observed information. The simulation was implemented in base R \citep{rcore2025}.

\begin{figure}[t]
\centering
\includegraphics[width=\textwidth]{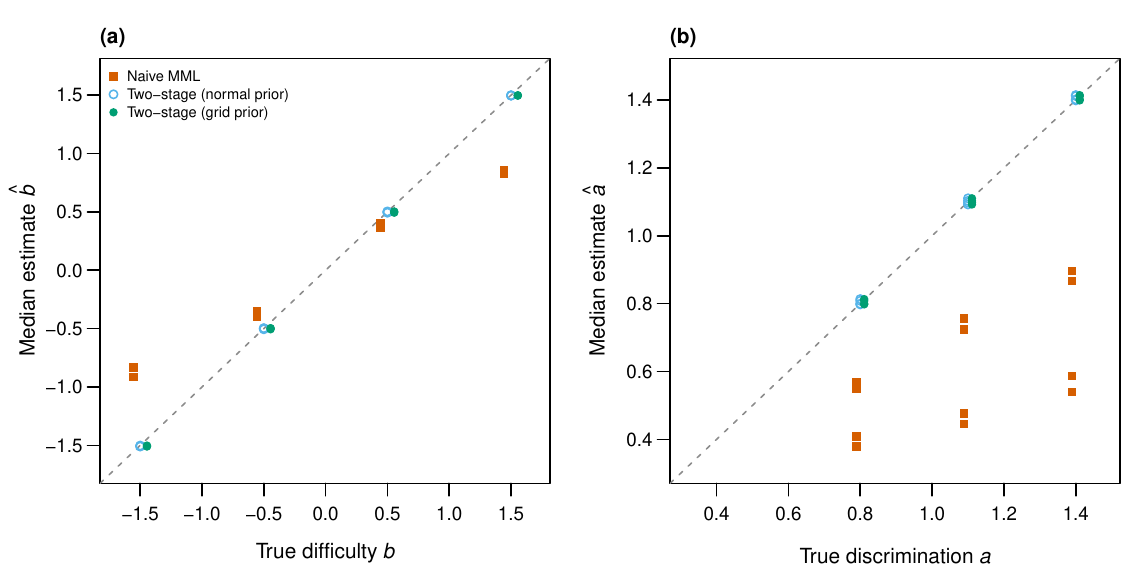}
\caption{Monte Carlo median estimates of the focal difficulties $b_i$ (panel a) and discriminations $a_i$ (panel b) against their true values; the dashed line marks equality. Medians are shown because the naive fit diverges in a fraction of replications (Table~\ref{tab:sim} reports mean-based summaries). Points are horizontally jittered for legibility. The full-data reference is omitted: it coincides with the two-stage grid-prior estimates to within optimizer tolerance.}
\label{fig:sim}
\end{figure}

Table~\ref{tab:sim} summarizes item-averaged absolute bias, root mean squared error (RMSE), and coverage. Figure~\ref{fig:sim} plots Monte Carlo median estimates against the true values. The naive fit was severely biased. Its median estimates were shrunk toward zero by 0.65 for the extreme difficulties ($|b_i| = 1.5$) and fell between 39\% and 71\% of the true values for the discriminations, for item-averaged absolute median bias of 0.38 in $b$ and 0.50 in $a$. Its nominal 95\% intervals covered the true values only 67\% and 58\% of the time. In addition, 3\% of its item parameter estimates reached the box constraints, nearly all beyond the true values and away from zero; these divergent fits offset the shrinkage of the typical fit, so the mean-based bias in Table~\ref{tab:sim} understates the naive fit's error. The grid-prior two-stage estimates coincided with the full-data estimates to within optimizer tolerance (maximum absolute difference $6 \times 10^{-6}$), so their bias, RMSE, and coverage are identical, and their intervals attained the nominal 95\% coverage for both parameters. The normal-summary variant matched the grid variant to three decimal places in every reported summary, consistent with the posterior-normality argument of Section~\ref{sec:propagation}.

\begin{table}[t]
\centering
\small
\caption{Item-averaged absolute bias, root mean squared error (RMSE), and coverage of nominal 95\% intervals for the focal item parameters across 500 replications ($N = 2{,}000$ examinees and 12 focal items per replication). Estimates were constrained to $a \in [0.02, 20]$ and $|b| \leq 8$; only the naive fit ever reached these bounds (3\% of its item parameters), so its bias and RMSE depend on the censoring at the bounds, and its bias understates its error (see text).}
\label{tab:sim}
\begin{tabular}{lcccccc}
\toprule
 & \multicolumn{3}{c}{Difficulty $b$} & \multicolumn{3}{c}{Discrimination $a$} \\
\cmidrule(lr){2-4}\cmidrule(lr){5-7}
Method & $|\text{Bias}|$ & RMSE & Cov. & $|\text{Bias}|$ & RMSE & Cov. \\
\midrule
Naive MML ($\theta \sim \mathcal{N}(0,1)$ population prior) & 0.219 & 1.711 & 0.67 & 0.336 & 1.534 & 0.58 \\
Two-stage, normal prior & 0.009 & 0.113 & 0.95 & 0.011 & 0.171 & 0.95 \\
Two-stage, grid prior & 0.009 & 0.113 & 0.95 & 0.011 & 0.171 & 0.95 \\
Full-data MML (reference) & 0.009 & 0.113 & 0.95 & 0.011 & 0.171 & 0.95 \\
\bottomrule
\end{tabular}
\end{table}

\section{Discussion}\label{sec:discussion}

\subsection{Relation to online calibration methods}\label{sec:online}

Proposition~\ref{prop:equiv} makes the relation to MEM precise. Each MEM E-step computes a posterior proportional to $f(\theta;\lambda^\ast)\prod_{i \in \Adm_j^{\Nf}} P_i \prod_{i \in \Adm_j^{\Foc}} P_i = c_j\,\pi_j(\theta)\prod_{i \in \Adm_j^{\Foc}} P_i$, so MEM run to convergence and Stage~2 share their maximizer and curvature, and the operational responses need not be revisited after the first pass.

The same framework explains the shortcomings of the other online methods. Method~A \citep{stocking1988} fixes ability at a point estimate, violating Remark~\ref{rem:posterior}. OEM \citep{wainermislevy2000} uses the correct Stage-1 posteriors but does not update them with the focal responses, so it is inconsistent \citep{ban2001}. Regression on plausible values drawn from $\pi_j$ uses the same priors but averages the log-likelihood over draws rather than integrating the likelihood, which attenuates the estimates; \citet{jewsburynydick2026} correct the attenuation in closed form, whereas the two-stage construction does not incur it.

\subsection{Uncertainty in the operational parameters}\label{sec:calunc}

Assumption~\ref{ass:known} ignores estimation error in $\xi_\Nf^\ast$. This is standard practice in fixed-parameter and online calibration, and the error is typically small relative to the sampling error of a focal analysis, because the operational parameters are estimated from far larger samples. When posterior draws $\xi_\Nf^{(1)}, \dots, \xi_\Nf^{(S)}$ from the operational calibration are available, calibration uncertainty can be propagated by running the two-stage analysis once per draw, with each run's Stage-1 priors conditioning on the same draw for all examinees, and then mixing the $S$ focal posteriors or pooling estimates by Rubin's rules \citep[cf.][]{jewsburynydick2026}. \citet{nydickjewsbury2026} develop this mixture-over-draws construction for item-parameter anchoring and prove its convergence to the modular (cut) posterior \citep{plummer2015,jacob2017,liugoudie2025,fraziernott2025}, in which information flows from the operational parameters to the focal ones but not back, so that, as in fixed item parameter calibration \citep{kim2006}, a misspecified focal model cannot distort the operational scale. Proposition~\ref{prop:equiv} is what makes that construction applicable to the present setting: conditional on each draw, the two-stage analysis is exactly the full observed-vector analysis with the nonfocal parameters fixed at that draw. The draws must be shared across examinees within a run. Marginalizing over a common draw yields a joint prior for $(\theta_1, \dots, \theta_N)$ that is dependent across examinees, and this dependence carries the shared component of calibration uncertainty, such as uncertainty in the location and scale of the operational metric. Drawing independently for each examinee would let this component average out across examinees and so understate it.

\subsection{Limitations}\label{sec:limitations}

Exactness is relative to the full observed-vector model, so the two-stage analysis inherits that model's assumptions rather than relaxing them. First, Assumption~\ref{ass:selection} requires routing to depend on ability only through the modeled responses. If an operational algorithm routes on response times or on performance in task types outside the scoring model, selection depends on observed data that the analysis omits, and ignorability fails for the same reason as in Remark~\ref{rem:allnonfocal}. The remedy is to bring those quantities into the Stage-1 model. Stage~2 is unaffected, because it receives nonfocal information only through $\pi_j$. Second, misspecification of the operational model propagates into $\pi_j$ exactly as it would into the full-vector analysis. This matters most for DIF audits between groups whose ability distributions differ from $f(\cdot;\lambda^\ast)$. With dozens of nonfocal responses per examinee, the population density contributes little to $\pi_j$. Where it does matter, a group- or covariate-conditional density $f(\theta \mid x_j; \lambda^\ast)$, with $\lambda^\ast$ again treated as known, can replace $f(\theta; \lambda^\ast)$ in Stage~1. Proposition~\ref{prop:equiv} still holds, because it is established examinee by examinee. Third, local independence between focal and nonfocal responses is assumed throughout; position or context effects on embedded pretest items would violate the factorization in either formulation. Finally, the simulation is limited to a unidimensional 2PL model with 30 nonfocal responses per examinee. There, the normal summary was indistinguishable from the grid. With short tests, or multidimensional abilities measured by few items per dimension, $\pi_j$ can be markedly non-normal, and the grid or Monte Carlo representations are the safer choice.

\subsection{Conclusion}\label{sec:conclusion}

Adaptive administration makes analyses of item subsets look like a missing-data problem. Proposition~\ref{prop:equiv} shows that they can instead be treated as a problem of prior specification. Once each examinee's ability prior is the posterior given all of their nonfocal responses under the operational parameters, the focal responses can be analyzed on their own, and the result is exactly the full observed-vector analysis with the nonfocal parameters fixed. The adaptive design remains ignorable, the focal parameters are on the operational metric without linking, examinees who saw no focal items can be dropped, and the focal model can be fit with general-purpose software at the scale of the focal data. The requirements are correspondingly specific. Stage~1 must condition on the complete nonfocal response vector and on nothing else, the object carried forward must be the posterior rather than a point estimate, and Stage~2 must omit any population model. When operational scoring computes an ability posterior under the operational parameters and the focal items are unscored pretest items, that posterior already is $\pi_j$. For audits of operational items, it requires only rescoring with the audited items removed. A testing program that retains these posteriors, in any of the representations of Section~\ref{sec:propagation}, therefore resolves the nonignorability created by adaptive routing once, at scoring, rather than in each subsequent analysis.

\bibliographystyle{apacite}
\bibliography{references}

\appendix

\section{Derivation of the Observed-Data Likelihood}\label{app:derivation}

Fix examinee $j$ and suppress the index. Under Assumption~\ref{ass:selection}, the interaction consists of an alternating sequence of actions and responses. Conditional on $\theta$, the joint density of a realized trajectory of length $T$ with actions $d = (v_1, \dots, v_T)$, $v_t \in \bank$, terminal action $\mathsf{stop}$, and responses $y^{\obs} = (y_{v_1}, \dots, y_{v_T})$ is
\[
\Biggl[\prod_{t=1}^{T} q_t\bigl(v_t \mid h_{t-1}; \phi\bigr)\, P_{v_t}\bigl(y_{v_t} \mid \theta; \xi_{v_t}\bigr)\Biggr]\, q_{T+1}\bigl(\mathsf{stop} \mid h_T; \phi\bigr),
\]
where each response factor equals $P_{v_t}(y_{v_t} \mid \theta; \xi_{v_t})$ by local independence: given $\theta$ and the identity of the administered item, the history carries no further information about the response.\footnote{Apparent violations of local independence in adaptive data are artifacts of conditioning on less than the full history; see \citet{mislevychang2000}. Genuine context or order effects would violate this factorization and are outside the model.} Collecting the $q$-factors into $g(d, y^{\obs}; \phi)$ as in \eqref{eq:g} and, because the administered items are distinct, the response factors into $\prod_{i \in \Adm} P_i(y_i \mid \theta; \xi_i)$, then multiplying by $f(\theta; \lambda)$ and integrating over $\theta$, gives
\[
p\bigl(d, y^{\obs} \mid \xi, \lambda, \phi\bigr)
= g\bigl(d, y^{\obs}; \phi\bigr) \int \prod_{i \in \Adm} P_i\bigl(y_i \mid \theta; \xi_i\bigr)\, f(\theta; \lambda) \dd\theta,
\]
which is \eqref{eq:obslik}. Because the mechanism is specified generatively, no reference to hypothetical values of unadministered items is needed; the factorization holds at the realized data, the form of ignorability sufficient for direct-likelihood and Bayesian inference \citep{rubin1976,seaman2013}. Under Assumption~\ref{ass:distinct}, the factor $g$ carries no information about $(\xi_\Foc, \eta)$ and may be dropped. The same computation covers truncation. Let $\tau$ be a stopping time, a step at which the decision to truncate is a function of $h_\tau$ alone. Given $\theta$ and $h_\tau$, the probabilities of all continuations sum to one, so the data retained up to the truncation point, $(v_1, y_{v_1}, \dots, v_\tau, y_{v_\tau})$, have density
\[
\Biggl[\prod_{t=1}^{\tau} q_t\bigl(v_t \mid h_{t-1}; \phi\bigr)\Biggr] \int \prod_{t=1}^{\tau} P_{v_t}\bigl(y_{v_t} \mid \theta; \xi_{v_t}\bigr)\, f(\theta; \lambda) \dd\theta,
\]
with the event that the rule truncates at $\tau$ a function of $h_\tau$ and hence absorbed, like the $q$-factors, into the design term. This is \eqref{eq:obslik} with the administered set replaced by its retained prefix, so ignorability is preserved under truncation, as Remark~\ref{rem:allnonfocal} uses; a truncation point whose occurrence depends on the unrealized continuation is not a stopping time, and the continuation probabilities no longer integrate out.

\end{document}